\documentclass{iopjournal}

\usepackage{amsmath}
\usepackage{amsfonts}
\usepackage{amssymb}
\usepackage{cite}
\usepackage{subcaption}

\begin{document}

\articletype{Letter} 

\title{Winding number from quantum correlations at finite temperature}

\author{Frederick del Pozo$^1$\orcid{0000-0003-3317-4392}}

\affil{$^1$Laboratoire Kastler Brossel, Sorbonne Universit\'{e}, CNRS, ENS-PSL Research University, 
Coll\`{e}ge de France; 4 Place Jussieu, 75005 Paris, France , }

\email{frederick.delpozo@lkb.upmc.fr}


\begin{abstract}
We study the topological Kitaev wire at non-zero temperatures, and show that the topological index $\nu = 0, \pm 1$ is entirely characterized by quantum correlations. 
The topological and trivial phases are characterized by a winding number $\nu = 0,1$ which can be written as a sum of two-point correlation functions. The definition of quantum correlations we use are found to be insensitive to the operator ordering, which we show implies that the topological index is genuinely quantum. We map the thermal phase diagram of the Kitaev wire by numerically evaluating the winding number $\nu$, and by comparing with the \emph{fermion logarithmic negativity}. We find that the quantum critical fan corresponds approximately to the region where $\nu$ deviates strongly from its quantized values.
\end{abstract}

\section{Introduction}
Phase transitions occurr at critical points, where fluctuations generally diverge in a universal manner leading to a fundamental change of the system properties. At zero temperature $T = 0$, these fluctuations are entirely quantum, while at non-zero $T$ thermal excitations dominate, and classical theories accurately describe the critical behaviour of the system \cite{ Henkel2008, Sachdev2011}. Disentangling quantum and classical fluctuations has thus been an active area of research over the last decades \cite{Sachdev2011}.
A physically intuitive way to quantify the \emph{quantumness} of two-point correlation functions in general quantum systems was developed by \cite{Malpetti2016, FrerotRoscilde2016, Frerot2019}: the quantum correlation function is defined as the difference between the full two-point function and the response function. The quantum correlation is then simply the deviation of the classical fluctuation-response relation, and was shown in particular to be intimately related to entanglement witnesses such as the quantum Fischer information \cite{Frerot2022, Frerot2019, Braunstein1994}. Using this technique it was recently shown that quantum fluctuations, while subdominant, still become singular and encode genuinely quantum information at non-zero temperatures \cite{Frerot2019, Frerot2022}. Therefore, quantum critical phenomena remain relevant beyond $T = 0$.

An example of particularly quantum states of matter are topological phases in zero temperature many-body systems, which are predicted to be very robust against local perturbations. Topological phases are, unlike their ordinary counterparts, characterized by a quantized invariant, referred to usually as the \emph{topological index} \cite{Thouless1982, Avron1983, Chiu2016, Kitaev2009}. Additionally, these phase transitions are not accompanied by a breaking of a continuous symmetry, such that they remain possible in $d \leq 2$ spatial dimensions. Another hallmark feature of topological states is the existence of zero-energy excitations, localized at the boundaries between two distinct topological phases. Characterized entirely by the topological features of the ground-state, topological phases are expected to resist decoherence effects induced by (weak) disorder, impurities and thermal perturbations \cite{Kitaev2003, Knapp2018, Mazza2013}. This has made them promising candidates for fault-tolerant quantum computing and information storage hardware \cite{ Kitaev2003, Mazza2013, Lahtinen2017, Mazza2016, Mazza2018, Knapp2018, Kitaev2001}.
As such, they are especially fascinating to study from a quantum correlation perspective, when temperature is increased. 

In the following, we focus in particular on the case of a one-dimensional chain of spinless fermions, known also as the \emph{Kitaev wire} \cite{Kitaev2001}, a prototypical example of a topological superconductor \cite{Alicea2012}.
In the topological phase, characterized by the so-called (integer) \emph{winding number} $\nu$, exponentially localized Majorana fermions can be found at the edges of an open chain. As the critical point is approached, they bleed into the bulk as the correlation length diverges, until in the trivial phase the two modes hybridize. Recently, we showed in \cite{delpozo2023} that the winding number of the (short-range) Kitaev wire can be written as a sum of two-point correlation functions, and that at the critical point of a periodic wire the ground-state is given by an equal superposition of $\nu = 0$ and $\nu = 1$, leading to an effective $\nu  =1/2$ half-integer state. In the case of two chains, this leads to a many-body entangled ground state, which remains stable also in the limit of strong interactions and disorder \cite{delpozo2023, delpozo2025}.

In the following, we calculate the quantum and classical correlations of the thermal Kitaev wire \cite{Malpetti2016, FrerotRoscilde2016}, and show that the winding number of the periodic chain is entirely \emph{quantum}. 
First, we review the Kitaev wire and the definition of the topological index through two-point correlation functions. Then, we analytically derive the quantum correlation functions from the thermal density matrix of a periodic chain, and show that $\nu$ is entirely determined by the quantum correlations. Finally, we extract the thermal phase diagram by calculating $\nu$ at finite temperature.s

\section{The model}
The Kitaev wire \cite{Kitaev2001} is a celebrated toy-model capturing the topologically non-trivial Majorana physics in superconducting one-dimensional chains, defined by the tight-binding Hamiltonian
\begin{equation}\label{eq:Ham_K}
    H_{F} = \sum_{j= 1}^{N}\left[ ta^{\dagger}_{j}a_{j+1} + \Delta a^{\dagger}_{j+1}a^{\dagger}_{j} - \frac{\mu}{2}a^{\dagger}_{j}a_{j} + \mathrm{hc.}\right]
\end{equation}
Here $\mu$ is the chemical potential, $t$ is the nearest-neighbour hopping amplitude and $\Delta$ is the effective ($p-$wave) super-conducting pairing strength, while $a_{j}$ and $a_{j}^{\dagger}$ denote spinless Fermion operators which satisfy \emph{anti-commutation} relations. We define the lattice-spacing of the wire as $\tilde{a}$, such that $L = N\tilde{a}$ is the physical length. In the case of periodic boundary conditions, we can instead consider the momentum-space modes, living on the Brillouin zone $\left[ -\pi/\tilde{a}, \pi/\tilde{a}\right]$. Throughout, and without loss of generality \cite{Kitaev2001, Alicea2012, delpozo2023}, we take $\Delta = -t$ and $t = 1$, leaving $\mu$ as the only free parameter of the model. 
\begin{figure}[h!]
    \centering
    \includegraphics[width=0.55\linewidth]{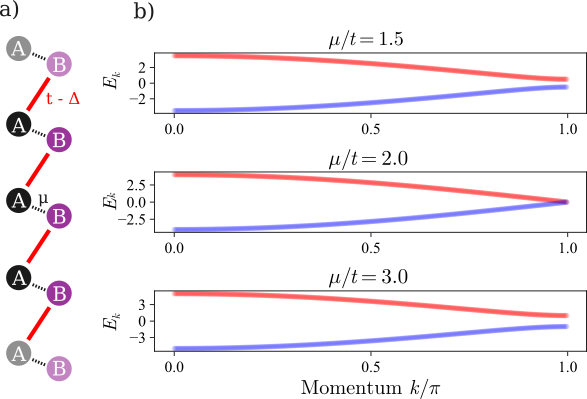}
    \caption{a) Schematic representation of the Kitaev wire, with A(B) denoting the $\gamma_{A(B)}$ Majorana fermions making up a single $a_{j}$ spinless Fermion, with $\mu$ (black) and $(t - \Delta)$ (red) pairings. When $\mu > 2t$, the Majoranas fuse into $a_{j}$ (trivial phase), while for $\mu < 2t $ they bind across sites (topological), leaving two unpaired edge modes at either side. b) The Bogoliubov bands $E_{k} = \sqrt{\epsilon_{k}^{2} + |\Delta_{k}|^{2}}$ for three different $\mu$ values. At $\mu/t =2.0$, the critical point, the gap closes, leading to the formation/destruction of inter-site bonds. Calculated for PBCs and $N = 10^{3}$ sites.}
    \label{fig:fig1}
\end{figure}

At $T = 0$ temperature the model hosts a topological phase transition. 
This was explained very intuitively by Kitaev in his seminal paper \cite{Kitaev2001}, in terms of non-trivial and non-local pairing terms of Majorana fermions, see Fig.~\ref{fig:fig1}a). 
Writing $a_{j} = (\gamma^{A}_{j} + i\gamma^{B}_{j})$, the Kitaev wire defined by Eq.~\eqref{eq:Ham_K} can be equally written in terms of the two distinct Majorana species $\gamma^{A(B)}$. The chemical potential term couples two Majoranas on the same site $\sim \mu \gamma^{A}_{j}\gamma^{B}_{j}$ while the hopping/pairing terms for $\Delta = -t$ lead to a pairing $\sim i\gamma^{A}_{j}\gamma^{B}_{j+1}$. Depending on $\mu/t$, the two distinct phases emerge: for $-2< \mu/t < 2$, the inter-site pairing dominates, leading to highly-localized and isolated Majorana modes at either edge in the case of open boundaries. They cost an exponentially small energy to excite, resulting in an approximately two-fold degenerate ground-state. For $\mu/t > 2$ or $\mu/t < -2$, the on-site pairing dominates leading to no edge-modes and no degeneracy \cite{Kitaev2001, delpozo2023}. For a schematic representation, see Fig.\ref{fig:fig1}a).

\section{Winding number and correlation functions at non-zero temperature}
The existence of the localized and zero-energy edge-excitations in open chains is intimately tied to the existence of a quantized \emph{topological invariant}. The two features are intrinsically related by the so-called bulk-edge correspondence \cite{Hatsugai1993, Hatsugai1994, Hatsugai2002}, and in the Kitaev wire is given by the integer \emph{winding number} $\nu = 0,\pm1$. Higher order phases of $\nu = \pm 2$ etc. are possible if longer-range pairing and hopping amplitudes are included. However, in the following we exclusively focus on the short-range Kitaev wire defined in Eq.~\eqref{eq:Ham_K} above. In this case, the winding number can directly be related to a $\mathbb{Z}_{2}$ invariant
by exploiting the particle-hole symmetry and mapping the momentum-space representation onto the Bloch sphere \cite{delpozo2024}. The resulting physical picture is very intuitive, relating the ground-state occupations at the edges of the Brillouin zone to effective magnetizations at the poles of the sphere. In the case of periodic boundaries, we can then also obtain an exact representations in terms of real-space, single-particle correlation functions. 

We begin by expressing the Hamiltonian in Eq.~\eqref{eq:Ham_K} in momentum space 
\begin{equation}\label{eq:FKitaev_Ham}
    H_{F} = \sum_{k}\left[ \epsilon_{k}a^{\dagger}_{k}a_{k} + \Delta_{k}a^{\dagger}_{k}a_{-k}^{\dagger} + \mathrm{hc.}\right]
\end{equation} 
with $\epsilon_{k} = (2t \cos(ka) -\mu)$ and $\Delta_{k} = 2i\Delta \sin(k)$. Notice the anti-symmetric pairing potential when $k \rightarrow -k$, which defines the $p-$wave superconductor. 
The Hamiltonian is diagonalized by particle-hole symmetric (PHS) modes referred to ``Bogoliubov quasi-particles'' and bands $\pm E_{k}$. Due to the PHS we can fix a single branch to define the quasi-particle operators. For example, choosing the energy branch as the defining modes, we write
$    a_{k} = u_{k}\eta_{k} + v_{k}\eta^{\dagger}_{-k} $
satisfying $u^{*}_{k}u_{k} + v^{*}_{k}v_{k} = 1$ to conserve the anti-commutation relations.
With this constraint, we obtain
\begin{equation}\label{eq:uk_vk}
\begin{aligned}
  &|u_{k}|^{2} = \frac{1}{2}\left[1 - \frac{\epsilon_{k}}{E_{k}} \right], \  \ \mathrm{ and} \ |v_{k}|^{2} = \frac{1}{2}\left[1 + \frac{\epsilon_{k}}{E_{k}} \right] \  \ \mathrm{with} \ \ E_{k} = \sqrt{\epsilon_{k}^{2} + \Delta_{k}^{*}\Delta_{k}}
\end{aligned}
\end{equation}
Thus, up to a constant, $H = \sum_{k} E_{k} (\eta^{\dagger}_{k}\eta_{k} - \eta_{-k}\eta_{-k}^{\dagger})$, where we used the PHS to write the negative energy branch in terms of the positive energy quasi-particles. Without loss of generality. we choose $u_{k}$ real and $v_{k} = e^{-i\varphi}|v_{k}|$
with $e^{i\varphi} = \Delta_{k}/|\Delta_{k}| = i$, so $\phi = \pi/2$. In general, there is a gap between both branches, however at $\mu = \pm 2t$ the gap closes (see Fig.~\ref{fig:fig1}b) ) which is a necessary condition for the topological invariant to change \cite{Kitaev2001, Alicea2012, delpozo2023}.
\begin{figure}[h!]
    \centering
    \includegraphics[width=0.55\linewidth]{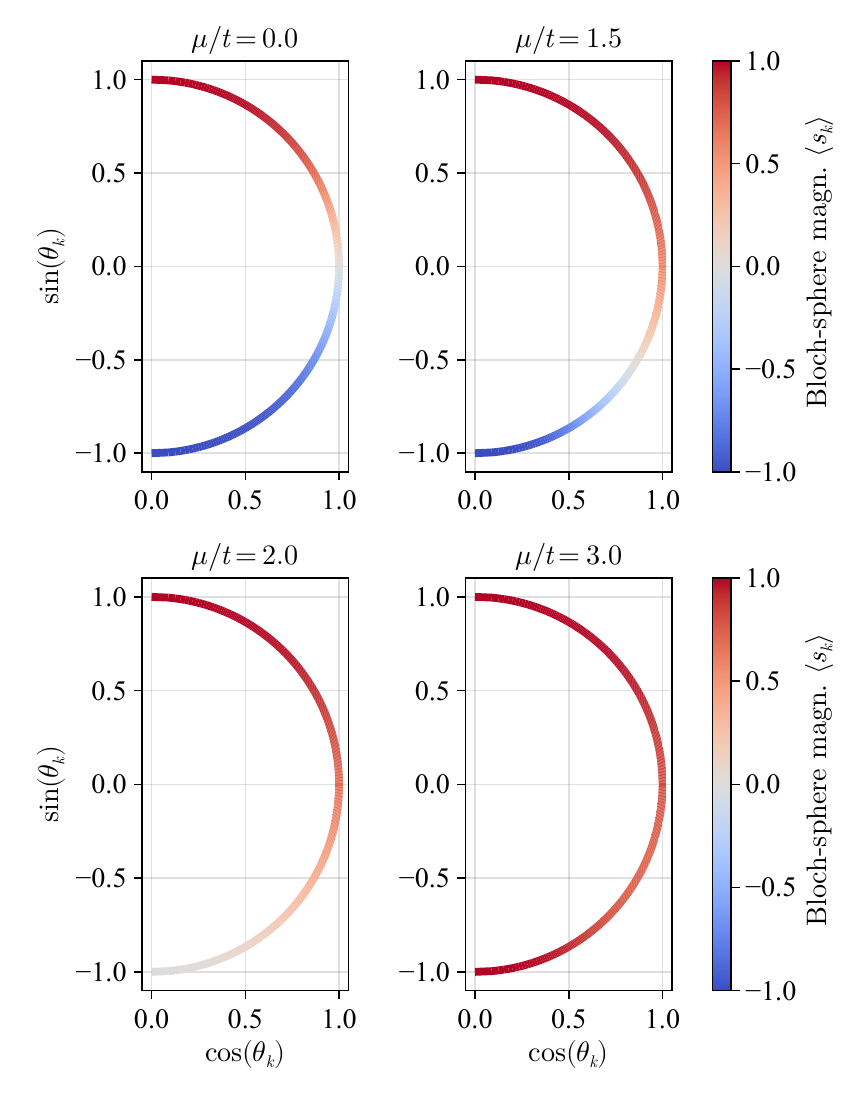}
    \caption{Bloch-sphere magnetization $\langle s_{k}\rangle$ as a function of $k$, for representative chemical potentials $\mu/t = 0, 1.5, 2.0$ and $3.0$. Calculated for $N = 10^3$ sites and PBCs. }
    \label{fig:fig2}
\end{figure}

This invariant is given by the \emph{winding number}, which originally was formulated from the Berry phase of the ground state. However, as was shown in \cite{delpozo2023, delpozo2025}, the topological winding number of the short range Kitaev wire $\nu = \pm 1, 0$ is also entirely determined by the $k = 0$ and $k = \pi$ occupations of the Fermion modes.
Defining $\langle s_{k}\rangle \equiv ( \langle a^{\dagger}_{k}a_{ k}\rangle -  \langle a_{-k}a^{\dagger}_{-k} \rangle)$ one finds
\begin{equation}
    \nu = \frac{1}{2}\left( \langle s_{k = 0}\rangle  - \langle s_{k= \pi}\rangle\right)
\end{equation}
At $T = 0$ temperature, the ground state of the model is determined by the BCS state, such that for $-2t < \mu < 2t$ we find $\nu = \pm 1$ (depending on the sign of $t/\Delta$), while for $\mu > 2t$ or $\mu < -2t$ we have $\nu = 0$, ie. the trivial phase. This makes a direct link with the Bloch-sphere of a spin in a magnetic field \cite{delpozo2023}. 
Writing $|u_{k}|^{2} = \cos^{2}(\theta_{k}/2)$ and $|v_{k}|^{2} = \sin^{2}(\theta_{k}/2)$, the $\langle s_{k}\rangle$ can be interpreted as an effective magnetization. 
These are plotted in Fig.~\ref{fig:fig2} for representative examples of the topological, trivial and critical point at $\mu/t = 2.0$. 
For $-2<\mu/t < 2$, the effective Bloch-sphere magnetization $\langle s_{k}\rangle$  is ``$+1$'' at $k = 0$ and ``$-1$'' at $k = \pi$, ie. the vector \emph{winds once} around the sphere. For $\mu/t > 2$, we find instead that it remains in the northern hemisphere defined by $\langle s_{k}\rangle  >0.5$. Finally, at $\mu/t =2.0$ we notice that the $k = \pi$ magnetization is zero, implying that the wire is in an equal superposition of $\nu = 0$ and $\nu = 1$, leading to an effective fractional state with $\nu = 1/2$ \cite{delpozo2023}.

Now, let us derive the correlation functions $s_{k}$ at non-zero temperature.
The thermal density matrix $\rho_{\mathrm{th.}}$ at temperature $T = 1/\beta$ is given by the usual expression
\begin{equation}\label{eq:thermal_density}
    \rho_{\mathrm{th.}} = \frac{1}{Z}e^{-\beta H}, \ \mathrm{with} \ Z = \mathrm{tr}\left[ e^{-\beta H}\right]
\end{equation}
The occupation number for each $k-$mode at non-zero temperature is given in terms of the Bogoliubov quasi-particle distribution $N_{k}$ as 
\begin{equation}\label{eq:thermal_occup}
\begin{aligned}
     \langle a^{\dagger}_{k}a_{k}\rangle &=  |u_{k}|^{2}\langle N_{k}\rangle + |v_{k}|^{2} \langle 1 - N_{-k}\rangle = \frac{1}{2}\left[1 - \frac{\epsilon_{k}}{E_{k}}(1 - 2N_{k}) \right] 
\end{aligned}
\end{equation}
where we explicitly used the symmetry that $N_{k} = N_{-k}$. Substituting for the $\langle N_{k}\rangle$ the Fermi-Dirac distribution $f_{\mathrm{FD}} = 1/(e^{E_{k}\beta} + 1)$, we find
\begin{equation}
\langle a^{\dagger}_{k}a_{k}\rangle \equiv    n_{k} = \frac{1}{2}\left[1 - \frac{\epsilon_{k}}{E_{k}}\tanh(E_{k}\beta/2) \right]
\end{equation}
Similarly, we find for the anomalous correlation function 
\begin{equation}\label{eq:thermal_anom}
\begin{aligned}
     \langle a_{k}a_{-k}\rangle &=  u_{k}v_{-k}\langle 1 - N_{k}\rangle + v_{k}u_{-k} \langle N_{-k}\rangle  = u_{k}v_{k} (2 \langle N_{k}\rangle - 1)
\end{aligned}
\end{equation}
Here we used that $v_{-k} = -v_{k}$, consistent with the $p-$wave pairing of the Kitaev chain.
\section{Quantum correlations of the wire}
We now derive the \emph{quantum correlation} functions of the spinless fermion operators $a_{i}$ and $a_{i}^{\dagger}$, following the conventions of \cite{FrerotRoscilde2016, Malpetti2016}, resulting in the main result of this letter: that the winding number of the Kitaev wire is entirely determined by the quantum components of $\langle s_{k = 0,\pi}\rangle$.

Any physical quantum (sub-)system can be represented by a density matrix $\rho$, satisfying $\mathrm{tr}(\rho) = 1$. Thus, we can write it also in the suggestive form $\rho = exp(-\mathcal{K})/Z$, where $\mathcal{K}$ is a generalized Hamiltonian and $Z$ ensures the normalization of $\rho$ \cite{FrerotRoscilde2016}. Note, that only in thermal equilibrium, we may write $\mathcal{K} = \beta H$, where $\beta$ is the inverse temperature and $H$ the Hamiltonian of the (sub-)system. A correlation function of two operators $X$ and $Y$ is then calculated as a trace over $\rho$, ie. one writes
  $  \langle XY\rangle \equiv \frac{1}{Z}\mathrm{tr}\left[ e^{-\mathcal{K}} XY \right] $.
In imaginary time, define the imaginary ``time-evolution'' of an operator $X$ as $X(\tau) = e^{\tau \mathcal{K}} X e^{-\tau \mathcal{K}}$.
The \emph{quantum correlation function} of two operators $X$ and $Y$ is then defined as the difference \cite{Malpetti2016} 
\begin{equation}\label{eq:qcorrels}
\begin{aligned}
     C_{Q}(X,Y) \equiv  & \ C(X,Y) -\int_{0}^{1}\mathrm{d}\tau \langle {X}(\tau){Y}\rangle 
\end{aligned}
\end{equation}
where $C(X,Y)$ is the full correlation function, while $C_{Q}$ denotes the quantum component and the third term is the \emph{thermal} contribution.
The quantum correlation function $C_{Q}(X,Y)$ is therefore the difference between the full correlation and the \emph{linear-response of ${X}$ with respect to ${Y}$} \cite{FrerotRoscilde2016}. Therefore, it captures the deviation of the ``classical'' fluctuation-response relation \cite{Malpetti2016, FrerotRoscilde2016, Frerot2019}. As a consequence, $C_{Q} = 0$ when ${Y}$ or ${X}$ commutes with the Hamiltonian, or at infinite temperature, ie. $\beta = 1/T = 0$. At $T = 0$ instead, we find $C_{Q} = C$, ie. all correlations are quantum as long as $X$ or $Y$ do not commute with $\mathcal{K}$. In the following, we take $\mathcal{K} = \beta H$, ie. the density matrix is that of a thermal Gibbs ensemble defined in Eq.~\eqref{eq:thermal_density}, with correlation functions determined by Eqs.~\eqref{eq:thermal_occup}-\eqref{eq:thermal_anom}.

Now, let us derive the quantum correlations.
First, let us show that in the Bogoliubon basis $\eta_{k}$ and $\eta^{\dagger}_{k}$, the quantum correlation function is simply given by
\begin{equation}\label{eq:number_eta_Q}
    \langle \eta^{\dagger}_{k}\eta_{q}\rangle_{Q} = \delta_{k,q} f_{FD}\left(E_{k}, \beta\right) \left[1- \frac{e^{\beta E_{k}} - 1}{\beta E_{k}}\right].
\end{equation}
This is because
  $  \langle \eta^{\dagger}_{k}(\alpha)\eta_{k'}\rangle  =
    e^{\beta \alpha E_{k}}\langle N_{k}\rangle \delta_{k,k'}$
since $\eta^{\dagger}_{k}(t) = e^{\alpha \beta H}\eta^{\dagger}_{k}e^{-\alpha \beta H}$ and $H = \sum_{q} E_{q}\eta^{\dagger}_{q}\eta_{q}$. Inserting this expression into the integral of Eq.~\eqref{eq:qcorrels} gives
\begin{equation}
    \int_{0}^{1}\mathrm{d}\alpha e^{E_{k}\beta \alpha} \langle N_{k}\rangle = \langle N_{k}\rangle \frac{e^{\beta E_{k}}-1}{\beta E_{k}}
\end{equation}
Therefore, we find directly Eq.~\eqref{eq:number_eta_Q}, after replacing $\langle N_{k}\rangle$ by the Fermi-Dirac distribution. As we are interested in the quantum correlation function of the original spinless Fermion operators $a_{k}$ and $a^{\dagger}_{k}$, we also require knowledge of $\langle \eta_{k}\eta^{\dagger}_{k'}\rangle_{Q}$, which is \emph{not} simply fixed by the anti-commutation relation, ie. $\langle \eta_{k}\eta_{k}^{\dagger}\rangle_{Q} \neq (1 - \langle \eta^{\dagger}_{k}\eta_{k}\rangle_{Q})$, unlike in the case of Bosons. Explicitly calculating $
    \langle \eta_{k}(\alpha)\eta^{\dagger}_{k}\rangle$ 
we obtain after integration over $\alpha$ the expression
\begin{equation}
    \langle \eta_{k}\eta_{k}^{\dagger}\rangle_{Q} = \langle 1 - \langle N_{k}\rangle\rangle + \frac{e^{-E_{k}\beta} -1}{\beta E_{k}}\langle 1 - \langle N_{k}\rangle\rangle
\end{equation}
Expressing $\eta_{k}$ and $\eta_{k}^{\dagger}$ in terms of $a_{k}$ and $a_{k}^\dagger$, we write the \emph{normal} and \emph{anomalous} correlation functions $n_{k}$ and $m_{k}$ of the original spinless fermions $a_{k}$ and $a_{k}^{\dagger}$ in terms of the \emph{quantum} Bogoliubov occupations $\langle \eta^{\dagger}_{k}\eta_{k}\rangle_{Q}$. Defining $\Gamma^{\pm}_{k}(\beta) = 1 \mp \frac{e^{\pm \beta E_{k}}-1}{\beta E_{k}}$ we find after some algebra that
\begin{equation}\label{eq:quantum_occ}
    \begin{aligned}
        \langle a^{\dagger}_{k}a_{k}\rangle_{Q} 
    &= n_{k} - \frac{\tanh(\beta E_{k}/2)}{\beta E_{k}} , \ \ \mathrm{and} \  \ 
         \langle a_{k}a^{\dagger}_{k}\rangle_{Q} = (1 - n_{k}) - \frac{\tanh(\beta E_{k}/2)}{\beta E_{k}}
    \end{aligned}
\end{equation}
The analogous expression for $\langle a_{k}a^{\dagger}_{k}\rangle_{Q}$ is obtained after switching $u_{k}$ and $v_{k}$ in the equation above. With these occupation numbers, we can now define the \emph{quantum} effective magnetization
\begin{equation}\label{eq:quantum_mag}
    s^{Q}_{k} \equiv \langle a^{\dagger}_{k}a_{k}\rangle_{Q} - \langle a_{-k}a_{-k}^{\dagger}\rangle_{Q}
\end{equation}

\section{\emph{Quantum} winding number and thermal phase diagram of the Kitaev wire}
Due to the symmetry of the Bogoliubov spectrum at $k = 0$, it directly follows that $E_{-k} = E_{k}$ and therefore also that $
    \tanh(\beta E_{k}/2)/(\beta E_{k}) = \tanh(\beta E_{-k}/2)(\beta E_{-k})$. 
As a consequence, we find that 
\begin{equation}
s^{Q}_{k} = n_{k} - (1 - n_{-k}) = s_{k}
\end{equation}
and hence the effective magnetization is an inherently \emph{quantum} correlation. Thus, by extension, the winding number is as well, ie. $\nu_{Q} = \nu$. 
While at $T= 0$ this is trivial, the fact that the topological invariant is entirely blind to thermal correlations at any temperature is a surprising feature. As a consequence, the winding number of the short-range Kitaev wire is a \emph{genuinely quantum} property, and hence can serve as a quantum witness. 

\begin{figure}[h!]
    \centering
    \includegraphics[width=\linewidth]{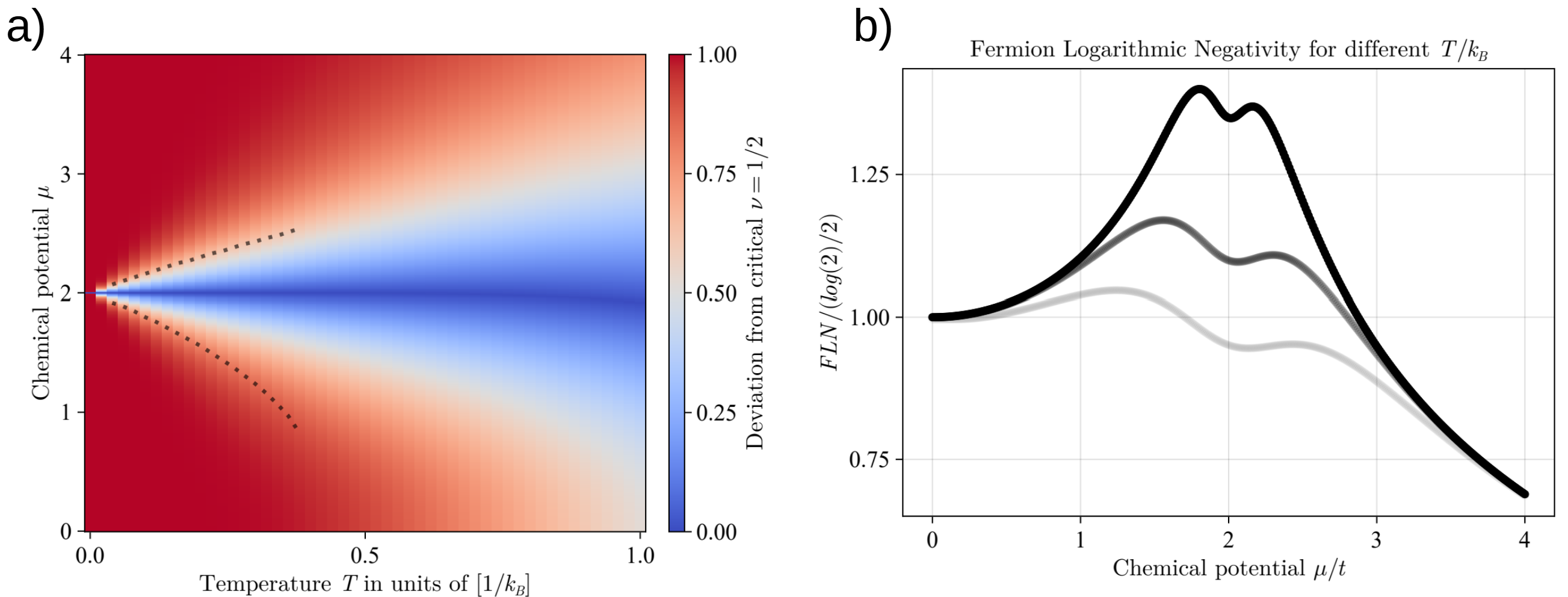}
    \caption{a) Thermal phase diagram of the short-range Kitaev wire, given as a function of $\Delta\nu_{1/2} \equiv 2|\nu(T, \mu) - 1/2|$, calculated for PBCs and $N = 10^{4}$ sites. A fan-like region opens up at $T > 0$, and we plot the boundaries of the quantum critical fan obtained from the local maxima of the \emph{fermion logarithmic negativity} as dotted lines (dark gray). The FLN was calculated for OBCs and $N = 10^2$ for an equally sized partition \cite{Choi2024}, see b) for $T = 0.1, 0.2$ and $T = 0.3$ (dark-to-light gray).}
    \label{fig4}
\end{figure}

A natural question which arises from this property is then whether or not we can use the topological index to probe the quantum critical region at finite temperature. This is also known as the quantum critical fan, a region where the quantum critical point influences the universal properties in a fan-like region at $T > 0$ temperature. 
To test this, we now calculate the winding number at non-zero temperatures numerically. 
For $T \ll 1$ it matches very well with the $T = 0$ quantized values of $\nu = 0$ for $\mu > 2t$ and $\nu = 1$ for $\mu/t < 2$. At $\mu = 2t$, it is instead given by $\nu =1/2$ due to the superposition of the two degenerate ground states. For larger temperatures, the region where $\nu$ deviates from its quantized values opens up in a fan-like fashion. In Fig.~\ref{fig4}a) we show $
    \Delta\nu_{1/2}(T, \mu) \equiv 2 | \nu(T, \mu) - 1/2| $
which quantifies the deviation from $\nu = 1/2$. The fan-like region opens up in a slightly anti-symmetric manner, with the $\nu = 1/2$ line remaining essentially fixed at $\mu/t = 2.0$ up to $k_{B}T = 1$. However, as was shown previously in \cite{delpozo2023, delpozo2025}, a deviation from quantized values alone is not sufficient to quantify a genuinely critical behaviour of the system. 
For this, we now compare the thermal winding number to the \emph{fermion logarithmic negativity} (FLN) \cite{Choi2024, Shapourian2019}. 

To summarise, the FLN is obtained from the spectrum of the correlation matrix $C_{mn} = \langle c_{m}c_{n}\rangle$, which we conveniently write in the Majorana fermion basis $c_{2m} = \gamma^{A}_{m}$ and $c_{2m-1} = \gamma^{B}_{m}$. It captures the genuinely \emph{quantum} contributions of many-body entanglement in thermal
mixed states \cite{Shapourian2019}. To avoid ambiguity at $\mu/t = 2$ for $T = 0$, where a mixed state leads to $\nu = 1/2$ for periodic chains, we follow the convention in \cite{Choi2024} and calculate the FLN in open chains of length $L = N\tilde{a}$. From the Majorana covariance matrix $\gamma$, we define $
    \Gamma = (\mathbb{I} + i\gamma)/2$,
and from the partially-transposed covariance matrices $\gamma_{+/-}$ (see supplementary material or \cite{Choi2024}) we define
\begin{equation}
    \Gamma_{\times} = \frac{\mathbb{I} + i\gamma_{-}}{2}\left(\frac{\mathbb{I} - \gamma_{+}\gamma_{-}}{2}\right)^{-1} \frac{\mathbb{I} + i\gamma_{+}}{2}
\end{equation}
Diagonalizing $\Gamma$ and $\Gamma_{\times}$ yields the spectra $\xi$ and $\zeta$, from which the FLN is calculated as
\begin{equation}\label{eq:FLN}
    \mathrm{FLN}\equiv \sum_{j =1 }^{2N} \left[ \frac{\log( (1 - \xi_{j})^2 + \xi^{2}_{j})}{4} + \frac{\log( \sqrt{ 1 - \zeta_{j}} + \zeta^{1/2}_{j} )}{2}\right]
\end{equation}

The quantum critical fan was recently probed in the Kitaev wire using the FLN, where the boundaries were identified by the two local maxima of the FLN at fixed $T$ as a function of $\mu$ (see Fig.~\ref{fig4}b)). 
We extracted the position of the maxima and super-imposed them on the finite temperature phase diagram in Fig.~\ref{fig4}a) above. The two boundaries are shown as dotted gray lines tracing out a fan-like region with clearly anti-symmetric boundaries with respect to $\pm \mu/t$. Especially for $\mu/t > 2$, the topological index reveals the quantum critical region to very good agreement, while for $\mu/t < 2$ it underestimates it. However, the two regions still overlap very well in the entire region. Where the two dotted lines end, we were unable to find two well-defined local maxima, which we attribute to a break-down of the quantum critical scaling within the fan \cite{Choi2024}. 

While in momentum space the winding number $\nu$ is determined by the occupations at $k = 0$ and $k = \pm\pi$, Fourier transforming these two-point functions back into real-space leads to an expression of $\nu$ in terms of non-local correlation functions $\langle a_{i}a^{\dagger}_{j}\rangle$ on the wire \cite{delpozo2023}. Therefore, our results suggest that the winding number, already a witness of genuinely quantum correlations in the system, is also a marker for the extended quantum critical region which exists beyond $T = 0$ temperature.

\section{Quantum anti-commutation relations from the variance of Majorana operators}
Finally, let us comment on the non-conservation of the anti-commutation relations mentioned earlier, and show how these actually probe the \emph{quantum variance} \cite{FrerotRoscilde2016} of the Majorana Fermion operators $\gamma^{A(B)}_{k}$. Summing the expressions in Eq.~\eqref{eq:quantum_occ} we find directly that
\begin{equation}
\langle a_{k}a^{\dagger}_{k}\rangle_Q +  \langle a_{k}a_{k}^{\dagger}\rangle_Q = \langle \{a_{k},a_{k}^{\dagger}\}\rangle - 2 \frac{\tanh(\beta E_{k}/2)}{\beta E_{k}} \neq 1
\end{equation}
While broken in general, the anti-commutation relations are obviously conserved for $T  = 0$ (ie. in the \emph{quantum} limit), since $\tanh(\beta E_{k}/2) \rightarrow 1$
and thus $1/(E_{k}\beta)\tanh(E_{k}\beta/2)\rightarrow 0$ for $\beta \rightarrow \infty$ for any $k$. In the opposite limit $\beta = 0$ (classical) the function instead becomes $1$, and the quantum correlations vanish entirely. Therefore, the quantum anti-commutation relations can then serve as genuine marker for the ``quantumness'' in thermal Fermion systems. This is not surprising, since the quantum correlations capture the difference between full correlations and the fluctuation response relation \cite{FrerotRoscilde2016}. Since the response function is insensitive to the operator ordering, we immediately find that $\langle [ a_{k}, a^{\dagger}_{k}]\rangle_{Q} = \langle [ a_{k}, a^{\dagger}_{k}]\rangle$, while $\langle \{ a_{k}, a^{\dagger}_{k}\}\rangle_{Q} \neq \langle \{ a_{k}, a^{\dagger}_{k}\}\rangle$. 
We plot them for the four representative examples of $\mu/t= 0, 1.5, 2.0$ and $3.0$ in Fig.~\ref{fig3} below, with lines of constant and representative values superimposed in black. 
\begin{figure}[h!]
    \centering
    \includegraphics[width=0.55\linewidth]{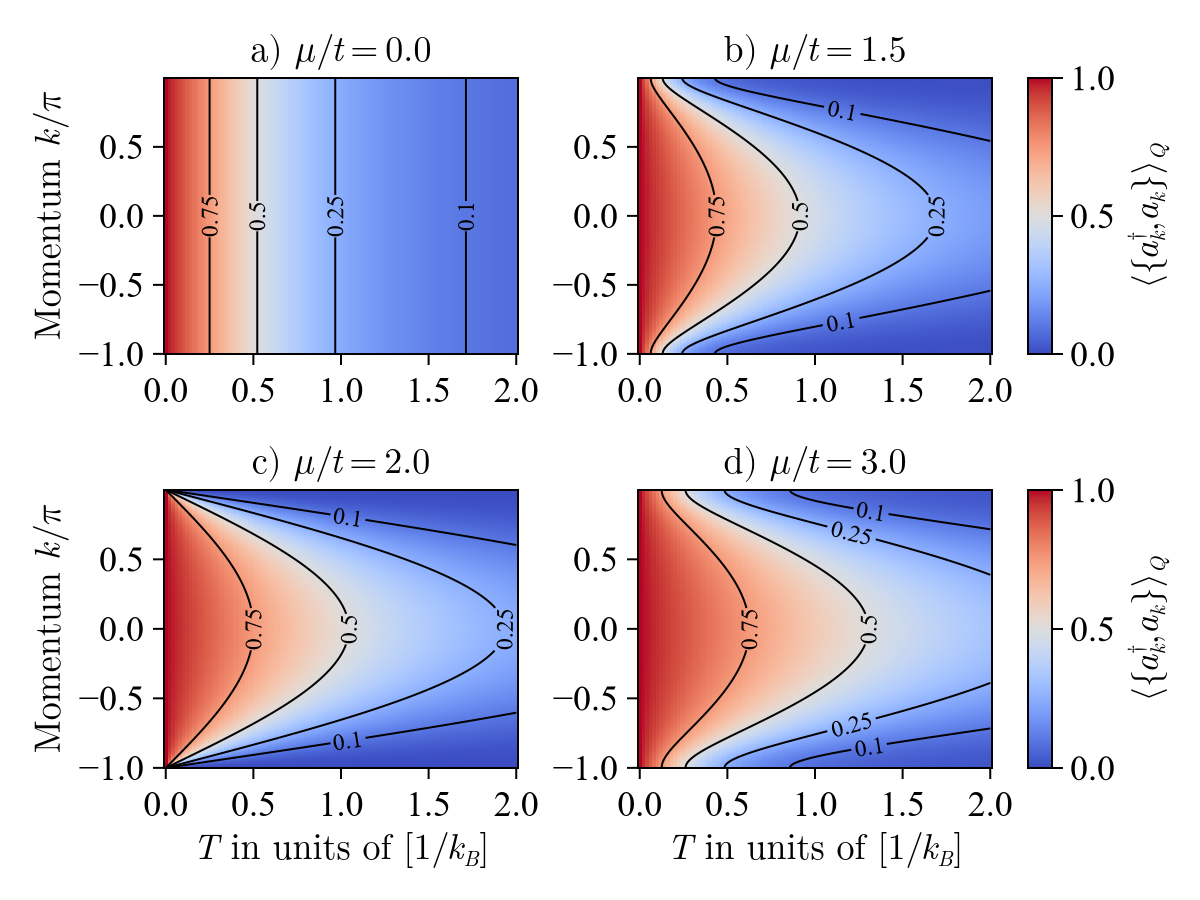}
    \caption{Quantum anti-commutator $\langle \{a_{k}, a_{k}^{\dagger} \}\rangle_{Q}$ relation as a function of momentum $k$ and temperature $T$. Blue regions correspond to values of $< 0.5$, while red $> 0.5$. At $T = 0$, the anti-commutators are equal to one, as expected, for all $k \in \left[ -\pi/\tilde{a}, \pi/\tilde{a}\right]$. The behaviour is visibly different at the critical point, panel $c)$, where we notice a sort of ``gap closing'' at $k = \pm \pi$. 
    A comparison with the Bogoliubov quasi-particle bands in Fig.~\ref{fig:fig1}b) makes the similarity apparent: While at the CP the gap vanishes, it reopens for $\mu > 2t$ and there is no clear difference visible between the topological and trivial regions, see panels b) and c). Calculated for PBCs and $N = 10^3$ sites.}
    \label{fig3}
\end{figure}

First, notice that for $\mu/t = 0.0$, the deviations are homogeneous for all $k$. This is due to the fact that for $t = \pm\Delta$ the Bogoliubov spectrum $E_{k}$ is flat. For non-zero $\mu$, the spectrum is still gapped at $k = 0$ and $\pm \pi$, while at $\mu = 2t$ it becomes gapless, and opens again for $\mu/t >2.0$, see Fig.~\ref{fig:fig1}b). A similar behaviour can be seen in the low-temperature deviations of the anti-commutation relations, see Fig.~\ref{fig3}c). For $T > 0$, the anti-commutation relation is broken instantly at $k = \pm \pi$ for $\mu = 2t$, while it remains approximately conserved over a range of temperatures for $\mu\neq 2t$.

To give another physical meaning to this probe, we notice that it captures exactly the \emph{quantum variance} of the Majorana modes $\gamma^{A(B)}_{k} \sim (a_{k} \pm a_{k}^{\dagger})$. For $\delta \gamma^{A(B)}_{k} \equiv \gamma^{A(B)}_{k} - \langle \gamma^{A(B)}_{k}\rangle$ we find
\begin{equation}
    \langle \delta\gamma^{A(B)}_{k}\delta \gamma^{A(B)}_{k}\rangle_{Q} = \langle a_{k}a_{k}^{\dagger}\rangle_{Q} + \langle a^{\dagger}_{k}a_{k}\rangle_{Q}
\end{equation}
Since $\langle \gamma^{A(B)}_{k}\rangle = 0$ on a particle-hole symmetric state, and thermal fluctuations only excite particle-hole pairs at $T > 0$, the quantum anti-commutation relation in particular probes a fundamental property of Majorana Fermions $\gamma^{A(B)}\gamma^{A(B)} = 1$, ie. that they are their own inverse. For the quantum correlations instead, we find $
  1 -  \langle \gamma^{A(B)}_{k}\gamma^{A(B)}_{k}\rangle_{Q}  = 2 \tanh(\beta E_{k}/2)/(\beta E_{k})$.
Thus, the quantum correlations of the wire allow us to gain deep insight into the thermal behaviour of the fundamental particles underlying the topological physics observed at $T = 0$ temperature.

\section{Conclusion and Discussion}
We showed that the winding number $\nu$ is a genuine quantum object and that it captures the quantum critical behaviour of the wire at finite temperature. By combining the formalisms in \cite{Malpetti2016, FrerotRoscilde2016} and \cite{delpozo2023}, we defined the \emph{quantum winding number} through quantum correlations at the edges of the Brillouin zone $k = 0, \pi$, themselves defined as the difference between the full two-point function and the thermal response function. Calculating the quantum occupation numbers of the original spinless Fermion operators, we showed that the winding number is insensitive to the thermal fluctuations at $T > 0$
temperatures. However, the \emph{quantum} anti-commutation relations are not, and capture the quantum variance of the Majorana operators underlying the topological physics of the Kitaev wire \cite{Kitaev2001}. This motivates future studies into the quantum critical properties of quantum wires.


This work focused primarily on the thermodynamic critical properties of a simple Fermion tight-binding model. A natural extension is therefore how these results extend to the bosonic cousin of the Kitaev wire, recently formulated in \cite{McDonald2018}. Similarly, investigating the effects of interactions \cite{herviou2016} and couplings \cite{delpozo2023, delpozo2025}, can be done within the same framework. 
From a dynamical perspective, we could also imagine investigating how $\nu$ and quantum correlations more generally evolve following a quench. Quantum quench dynamics has already been studied extensively from the perspective of entanglement entropy \cite{Peschel2008, DeNicola2021, Calabrese2007}, and quenches across thermal phase transitions were found to lead to universal critical behaviour \cite{Chandran2013, Maraga2015, Smacchia2015, Knap2017}. 


\ack{I would like to thank Nathan Dupont and Ir\'en\'ee Fr\'erot for interesting discussions on the topic, and Pierre-Louis Taillat and Magali Korolev for useful feedback on the manuscript. I am supported by the French National Research Agency, under Grant No. ANR-24-CE30-
6695 (FUSIoN).}

\data{The codes, data files used to generate the figures and supplementary information can be found at \url{https://github.com/thealexandriaproject/Quantum-Winding-Number}}


\bibliographystyle{iopart-num}
\bibliography{main}

\newpage

\section*{Supplementary Material}
This is the supplementary material to the paper ``Winding number from quantum correlations at finite
temperature''. Here we present additional details for the calculation of the Fermion Logarithmic Negativity (FLN) \cite{Choi2024, Shapourian2019}, following the conventions in \cite{Choi2024} to calculate the boundaries of the quantum critical fan region. 

\subsection*{Majorana correlation matrix} 
Following the conventions in \cite{Choi2024}, the FLN is calculated in the Majorana Fermion basis. This can be derived from the normal and anomalous correlation functions $g_{ij} = \langle a_{i}^{\dagger}a_{j}\rangle$ and $m_{ij} = \langle a_{i}a_{j}\rangle$ by expressing the Fermion operators in terms of their Majorana constituents.  Writing
\begin{equation}
    a_{j} = \frac{1}{\sqrt{2}}\left(\gamma^{A}_{j} + i\gamma^{B}_{j}\right)
\end{equation}
we find that 
\begin{equation}
    \begin{aligned}
        \gamma^{A}_{j} &= \frac{1}{\sqrt{2}}\left( a_{j} + a_{j}^{\dagger}\right)\\
        \gamma^{B}_{j} &= -i\frac{1}{\sqrt{2}}\left(a_{j} - a^{\dagger}_{j}\right)
    \end{aligned}
\end{equation}
Thus, we find for the correlation functions
\begin{equation}
\begin{aligned}
    \langle \gamma^{A}_{i}\gamma_{j}^{A}\rangle &= \frac{m_{ij} + m^{\dagger}_{ij} + g_{ij} + \delta_{ij} - g_{ji} }{2} \\
   \langle \gamma^{A}_{i}\gamma_{j}^{B}\rangle &= -i\frac{m_{ij} - m^{\dagger}_{ij} + g_{ij} - \delta_{ij} + g_{ji} }{2} \\
     \langle \gamma^{B}_{i}\gamma_{j}^{B}\rangle &= -\frac{m_{ij} + m^{\dagger}_{ij} - g_{ij} - \delta_{ij} + g_{ji} }{2}
\end{aligned}
\end{equation}
Following the convention that $c_{2j-1} = \gamma^{A}_{j} $ and $c_{2j} = \gamma^{B}_{j}$ with $j = 1, ..., N$, we can then construct the $2N\times2N$ Majorana-basis covariance matrix $\gamma_{ij}\equiv \frac{i}{2}\langle \left[c_{i},c_{j}\right]\rangle$. From this, we define the correlation matrix $\gamma$ as 
\begin{equation}
    \Gamma = (\mathbb{I} + i\gamma)/2
\end{equation}

\subsection*{Partial transpose}
From the correlation matrix $\gamma_{ij}$ we can now calculate the Fermion partial transposed matrices $\gamma^{\pm}_{ij}$. For a partition of the wire into a region $A$ and ``the rest" $B$, we define \cite{Choi2024}
\begin{equation}
\begin{aligned}
       \gamma^{\pm}_{ij} &= - \gamma_{ij} \ \ \mathrm{for} \ \ i,j\in A \\
        \gamma^{\pm}_{ij} &=  \gamma_{ij} \ \ \mathrm{for} \ \ i,j\in B   \\
         \gamma^{\pm}_{ij} &= \pm i\gamma_{ij} \ \ \mathrm{for} \ \ i(j) \in A , j(i) \in B 
\end{aligned}
\end{equation}
Then, we define the cross-correlation matrix
\begin{equation}
    \Gamma_{\times} = \frac{\mathbb{I} + i\gamma^{-}}{2}\left( \frac{1 - \gamma^{+}\gamma^{-}}{2}\right)^{-1}\frac{\mathbb{I} + i\gamma^{+}}{2}
\end{equation}

\subsection{Calculating the FLN}
The spectrum of $\Gamma$ is then denoted by $\xi_{j}$
, whereas the spectrum of $\Gamma_{\times}$ is denoted by $\zeta_{j}$ in the main text. From these, we can then calculate the FLN using Eq.~\eqref{eq:FLN} in the main text. In order to obtain the FLN from the Majorana occupations, we calculate the covariance at finite $T/k_{B}$, as given by Eq.~(A3) and ~(A4) of Appendix A in \cite{Choi2024}.


\end{document}